\documentclass{latex/webofc}
\input{latex/packages.tex}

\newcommand*{\TeV}{\ensuremath{\text{Te\kern -0.1em V}}}
\newcommand*{\GeV}{\ensuremath{\text{Ge\kern -0.1em V}}}
\newcommand*{\MeV}{\ensuremath{\text{Me\kern -0.1em V}}}
\newcommand*{\keV}{\ensuremath{\text{ke\kern -0.1em V}}}
\newcommand*{\eV}{\ensuremath{\text{e\kern -0.1em V}}}

\begin{document}

%
\title{HEP Packaging Coordination: Distributing the HEP software ecosystem on conda-forge}

\author{\firstname{Matthew} \lastname{Feickert}\,\orcidlink{0000-0003-4124-7862}\inst{1}\fnsep\thanks{Corresponding author \email{matthew.feickert@cern.ch}
Reproduction of this article or parts of it is allowed as specified in the CC-BY-4.0 license.} \and
\firstname{Christopher} \lastname{Burr}\,\orcidlink{0000-0003-0386-8182}\inst{2} \and
 \firstname{Lindsey} \lastname{Gray}\,\orcidlink{0000-0002-6408-4288}\inst{3} \and
 \firstname{Giordon} \lastname{Stark}\,\orcidlink{0000-0001-6616-3433}\inst{4}
}

\institute{University of Wisconsin-Madison, Madison, Wisconsin, USA
 \and
 CERN, Geneva, Switzerland
 \and
 Fermi National Accelerator Laboratory, Batavia, Illinois, USA
 \and
 University of Chicago, Chicago, Illinois, USA
}

\abstract{%
 The packaging of high energy physics software with robust, yet flexible, distribution methods is a complicated problem that has been met with multiple approaches by the community.
The HEP Packaging Coordination community project expands packaging of the HEP software ecosystem through building and distributing language-agnostic conda packages on the conda-forge package index.
Through use of the conda-forge community build cyberinfrastructure, computing platform specific optimized builds of packages can be created for selections of Linux, macOS, and Windows across x86-64, AArch64/ARM64, and ppc64le architectures.
In addition to supporting builds of ROOT, this work provides multi-platform packaging of a wide array of low-level-language phenomenology tools, the broader simulation stack, end-user-analysis tools and statistical frameworks, and the reinterpretation ecosystem.
Ongoing work is also supporting builds of LHCb experiment software and distributions of community software with experiment-specific patches applied for use in LHC physics analyses.

This process significantly lowers technical barriers across tool development by providing automatic packaging systems with source code, distribution through secure and transparent build cyberinfrastructure, and enables use through multi-platform optimized binary builds.
When combined with next generation scientific package management and manifest tools, the creation of fully specified, portable, and trivially reproducible multi-language software environments becomes easy and fast, even with the use of development platforms for hardware accelerators (e.g. CUDA on NVIDIA GPUs).
We provide an overview of the work  and suggest new distribution methods that are complementary to existing community technologies, such as CernVM-FS.

}
\maketitle

\section{Introduction}\label{sec:introduction}

Packaging of software and distribution of software in the high energy physics (HEP) ecosystem has historically been a complex and highly heterogeneous process given the needs and expectations of end-users and varying technologies that have existed over time and can change rapidly~\cite{Buckley:2006nm}.
While the HEP ecosystem has achieved great success with this heterogeneous approach it can lead to challenges in acquiring software outside of prescribed distribution methods, sharing of software tools across the broader open source ecosystem, and creates barriers for end-users in acquiring software in a useful and portable manner.
Through efforts of the HEP Packaging Coordination community project~\cite{matthew_feickert_chep_2026} --- that build upon previous HEP community efforts~\cite{Burr:2699537} --- a robust and flexible system for packaging and distributing HEP software as conda packages~\cite{conda_software} through the conda-forge package index~\cite{conda_forge} has been established.
Use of this packaging technology and software distribution are being further explored to improve the accessibility, portability, and reproducibility of the HEP software ecosystem.

For clarity in this writing, ``\emph{packaging}'' is defined as the process of defining, collating, and potentially building software projects into distributable units of software artifacts that an end-user can practically request, install, and use.
``\emph{Software distribution}'' is defined as the means by which packaged software is made available to end-users.
A ``\emph{software environment}'' is defined as the collection of (potentially packaged and unpackaged) software that is installed and/or made available to a user through directory trees and shell environment variables being manipulated to exist on the user's system shell paths.
Software environments are assumed to be different from the default state of a user's system, but are not required to be (e.g. in the case of a custom operating system distribution).

Examples of these terms that emphasize the heterogeneous nature of the ecosystem are the following packaging approaches.

\begin{itemize}
    \item \textbf{Source distributions} provide the entire source code of a software project as the distribution unit that an end-user can then download, build, and install on their system.
    Source distributions may be in the form of a version control system (e.g. Git) repository or a software archive (e.g. tarball or zip file).
    Source-optimized package management tools like Spack~\cite{Spack_2015} define their own build recipe systems, but these are build instruction sets for source distributions.
    Source distributions are the most common form of software packaging in the HEP ecosystem given they do not require an external system from the source code.
    \item \textbf{Operating system packages} provide archives of pre-built binaries of software projects that are meant to be globally installed on a user's system through an operating system's package manager.
    Operating system packages (e.g. \texttt{.rpm} for Red Hat Enterprise Linux-based Linux distributions, \texttt{.deb} for Debian-based Linux distributions) assume the existence of libraries and tools that are provided by the operating system and treat the entire operating system as a unified software environment.
    \item \textbf{Nix packages} provide a functional approach to software packaging that emphasizes reproducibility of builds from source distributions and composition.
    Use of Nix is rare in the HEP ecosystem as of 2026.
    \item \textbf{Python packages} provide both source distributions (sdists) and binary distributions (wheels) for Python software projects.
    Python packages are specifically designed for libraries in the Python programming language, though wheels may contain compiled extensions in other languages such as C, C++, or Rust.
    Python wheels with compiled extensions must have variations of the package built for each target computing platform (operating system and computing architecture), Python version, and Python ABI, which leads to assumptions on the versions of compilers used for each platform~\cite{pypackaging-native}.
    \item \textbf{Conda packages} provide binary distributions of software projects that are computing-platform specific but make no assumptions of underlying system libraries or tools down to low-level C library requirements (e.g. \texttt{glibc}).
\end{itemize}

These different packaging technology choices all generate package artifacts that can then be distributed in different manners.
Many packaging technologies provide community recognized package indexes and tools that facilitate distribution to end-users, though curation and distribution of software environments through Linux container images (e.g. Apptainer, Docker) or the read-only file system CernVM-FS (CVMFS)~\cite{Blomer:2011zz} are also common.\footnote{CernVM-FS is perhaps the most widely used and well known software distribution mechanism in the HEP ecosystem.}

An end-user can reasonably want to be enabled by software packaging and distribution technologies to easily create bespoke software environments that include HEP software with minimal effort and time using one toolchain across all computing systems.
This system should be multi-platform so that an end-user should not be concerned about whether the software they need exists readily on multiple target platforms (e.g. x86\_64-based Linux, AArch64-based Linux, ARM-based macOS) and additionally should be reproducible by default at the digest level so that the user does not need to be responsible for the methods of recreating an exact software environment.
We argue that a conda-based approach provides these capabilities without significant overhead or complexity for the end-user or software project maintainers.

\section{Conda packages}\label{sec:conda-packages}

The conda packaging format~\cite{conda_software} is general yet powerful.
A conda package is fundamentally a \texttt{zip} compressed archive (\texttt{.conda}) containing two Zstandard compressed \texttt{tar} archives (\texttt{.tar.zst}).
One archive contains relocatable files, platform-specific binaries, and, potentially for Unix-based platforms, symlinks.
The other archive contains metadata that comprehensively describes the package contents, provenance, requirements, and dependencies.
As the conda package format is language agnostic it can be used to effectively package any software as a conda package.
This has allowed for wide support of libraries and tools from Fortran (e.g. \href{https://github.com/conda-forge/lapack-feedstock}{LAPACK}), C++ (e.g. \href{https://github.com/conda-forge/boost-feedstock}{Boost}), CUDA (e.g. \href{https://github.com/conda-forge/cudnn-feedstock}{cuDNN}), Python (e.g. \href{https://github.com/conda-forge/scipy-feedstock}{SciPy}), and other languages used across science such as Rust and Go.
It also allows for software projects that expose interfaces in multiple languages to be packaged in their entirety as a single conda package (e.g. \href{https://github.com/conda-forge/root-feedstock}{ROOT}).

The conda packaging format has benefited from robust standards that are achieved through iterative improvements and hardening through the Conda Enhancement Proposals (CEP) process~\cite{CEPs}.
This has allowed for packaging of a complex software ecosystem to continue without invalidating or breaking existing conda packages.
For example, the conda package format requires that all build tools, linked libraries, and runtime dependencies specified in the package recipe --- that define how a conda package is built, packaged, and tested --- also exist as conda packages.
This bootstrapping system ensures that all dependencies of a package exist in a coherent format that is free of operating-system-level assumptions down to the low-level C library requirements --- which cannot be installed as conda packages themselves.
CEP 30~\cite{CEP30} defines ``virtual packages'' that represent these system-level dependencies, allowing conda packages to declare dependencies on these virtual packages without assuming their installation method.
Similar enhancements have allowed virtual packages for specific hardware features, such as CEP 46~\cite{CEP46} which defines the \texttt{\_\_cuda\_arch} virtual package for CUDA architectures.
This allows for robust definition of hardware acceleration dependencies.
Combined with the work by the NVIDIA open source team to provide the full CUDA stack of tools, from the CUDA compiler \texttt{nvcc} to the high-level development libraries, these standards have allowed for conda packages to be a robust and portable technology for CUDA-enabled software packaging and distribution.

The conda packaging format also allows for the creation of multi-platform packages.
A conda recipe can be built for all defined computing platforms that the underlying software supports without having to duplicate the recipe.
This allows for building conda packages across all computing platform combinations of operating systems and hardware architectures, such as Linux, macOS, and Windows on x86\_64, ARM, and PowerPC architectures (e.g. \texttt{linux-64}, \texttt{osx-arm64}, \texttt{win-arm64}).
Most importantly for the HEP software community, having x86\_64- and AArch64-based multi-platform builds for Linux allows for ensuring robust support and distribution across all computing systems that are available and prioritized in the community, such as for the upcoming HL-LHC era~\cite{CERN-LHCC-2022-005}.
Additionally, the conda packaging format already supports RISC-V architectures (e.g. \texttt{linux-riscv64}), which may be of interest to the HEP community in future experiments.
Beyond computing platforms, the conda packaging format also supports ``build variants'' that allow for creating multiple builds of the same package version with different configuration options, such as ``microarch'' level instructions for enabling Single Instruction, Multiple Data (SIMD) instruction sets and Message Passing Interface (MPI) standard specifications like MPICH and OpenMPI.
Build variants allow for optimizations to be applied throughout entire toolchains that can lead to performance that comes close to machine-level bespoke optimizations while retaining the ability to easily change and reproduce software environments.

Finally, the conda packaging format also allows for multiple rebuilds of a particular package version through including the build number as package metadata (where higher build numbers are preferred by package resolver software).
This allows for long-term support of older releases of software by rebuilding against newer compatible versions of dependencies while maintaining the same package version and source code.
Allowing for multiple package builds to exist simultaneously on a conda package index (a ``conda channel'') combined with a lack of operating-system-specific assumptions and digest-level lockfile tooling~\cite{Feickert:2025qru,fischer2025pixiunifiedsoftwaredevelopment} makes conda packages a compelling technology choice for robust long-term support software distribution and preservation.

\section{Conda-forge}\label{sec:conda-forge}
Building on the standards of the conda packaging format, conda-forge~\cite{conda_forge} is open source community cyberinfrastructure that acts as a ``forge'' for conda packages by providing global build infrastructure and automation systems driven through continuous integration actions on independent software project ``feedstock'' GitHub repositories under the conda-forge GitHub organization (\href{https://github.com/conda-forge/}{https://github.com/conda-forge/}).
The conda-forge community project also includes the \texttt{conda-forge} conda channel, which hosts all of the built package artifacts from the conda-forge build cyberinfrastructure.
Conda-forge also provides ``global pinning'' infrastructure to automatically migrate ABI changes across the entire ecosystem through long-running automated DevOps workflows.
This ensures that all packages on conda-forge are built coherently together and supports building and using all packages built on conda-forge together while minimizing the potential for conflicts.

As of September 2026, conda-forge builds and distributes over 34,000 conda packages which have resulted in over 48 billion package downloads (with over 1.5 billion monthly package downloads)~\cite{conda_forge-website}.
Despite the growing number of packages, as of September 2026, the public \texttt{repodata.json} files on conda-forge report a total size of all packages on conda-forge of around 25.2 TB.\footnote{The storage for the entirety of conda-forge and its bandwidth use is provided as an in-kind donation by Anaconda, Inc.}
The relatively small disk size is due to multiple design decisions in conda-forge Enhancement Proposals (CFEPs)~\cite{CFEPs} but most impactful is the prioritization of dynamic linking of shared libraries in conda-forge conda packages over statically linked libraries.
These choices make it possible for multiple organizations to provide full mirrors of conda-forge at affordable disk cost.
This allows for organization-specific security practices and organization-internal builds to be maintained on specific (and potentially private) conda channels that build on top of the conda-forge mirror.

\section{HEP Packaging Coordination}\label{sec:hep-packaging-coordination}

Based on evidence from work by the LHCb collaboration to use conda-forge packages of LHCb software for experiment use, the \href{https://hep-packaging-coordination.github.io/.github/}{HEP Packaging Coordination} community project~\cite{hep_packaging_coordination} on GitHub was created with the goal of creating multi-platform builds of HEP software for public use on conda-forge.
As of September 2026, HEP Packaging Coordination has over 120 packages from the broader HEP software community packaged and distributed through conda-forge with contributions from members of the ATLAS, CMS, LHCb, LEGEND, Belle II, SHiP, and DUNE experimental collaboration communities, as well as contributions from the Scikit-HEP, IRIS-HEP, ROOT Team, DIRAC, and CEDAR software organizations/collaborations, and from the HEP theory and phenomenology communities.
HEP Packaging Coordination aims to make the process of distributing robust and performant packages of HEP software a more streamlined community effort that also reduces the maintainer burden on individual software project maintainers by coordinating efforts and leveraging the conda-forge community resources and public cyberinfrastructure.
As an example, through leveraging the conda-forge migration system and community maintainership, the majority of HEP Packaging Coordination conda-forge packages that have any dependency on Python will have validated builds that support Python 3.15 before it is released on 1 October 2026.
This allows for the HEP Packaging Coordination community to lead software enhancement adoption without being constrained by operating-system-specific restrictions or concerns of breaking support across the broader HEP software ecosystem, as all existing packages on conda-forge are immutable.
Through engagement with the conda-forge community, HEP Packaging Coordination is also working to support the sometimes bespoke needs of the HEP software community.
Collaborations with the ROOT Team have been particularly fruitful, resulting in fewer LLVM-related patches in the ROOT conda-forge feedstock and in build enhancements being integrated into the main \texttt{root\_base} conda-forge conda package.

\section{Future Work and Outlook}\label{sec:conclusions}

While the conda-forge distribution model is robust, HEP Packaging Coordination also wants to be able to leverage the well-tested strengths of the HEP software community's existing distribution methods, namely CernVM-FS.
While LHCb has successfully integrated locked and reproducible conda software environment distribution through CVMFS with LbCondaWrappers~\cite{lbcondawrappers}, this technology is not scoped to be widely applicable across the broader HEP software community and different experiments.
Based on recent technologies introduced into the conda software ecosystem through the \texttt{rattler}~\cite{rattler} ecosystem of tools, there has been work to create \texttt{rattler-fs}~\cite{rattler_pr_1182}, a FUSE-based filesystem that transparently proxies data in the package cache on demand.
This would allow for bespoke conda-based software environments to be created on top of existing CVMFS-distributed layers without duplication of data and without end-user restrictions.

\section{Acknowledgements}\label{sec:acknowledgements}

Matthew Feickert and Giordon Stark are supported by the U.S. National Science Foundation (NSF) under Cooperative Agreement PHY-2323298 (IRIS-HEP).

\clearpage
\bibliography{bib/ref}

\end{document}